\documentclass[10pt,letterpaper]{article}

\usepackage[geometry]{sttex-common}
\usepackage{times}
\usepackage{iclr_print}
\usepackage[light]{sttex-theme}

\IfFileExists{preamble.tex}{\input{preamble.tex}}{}

\title{\textsc{xgemm}: Matrix-Free Gaussian and Time-Delay Kernel Operations}
\author{Julio Candanedo\\
    \small SparseTrace LLC \\
    \small \texttt{julio@sparsetrace.ai}}
\date{}

\begin{document}

\begin{abstract}
We introduce \textsc{XGEMM}, a GPU library for matrix-free exponential kernel products using tiled evaluation, fused reductions, and symmetry-aware computation.
For time-delay kernels, we develop \textit{Fung's trick}, a diagonal-streaming algorithm that exploits redundancy between overlapping delay windows.
A radix-factorized filtering cascade reduces the arithmetic complexity of delayed affinity evaluation from $O(K^2LD)$ to $O((K^2+KL)(D+\log L))$ for compatible lag weights, while avoiding quadratic intermediate storage.
Numerical experiments on Gaussian kernels assess accuracy, computational performance, and memory scalability, demonstrating the benefits of diagonal reuse for long delay windows.

\end{abstract}

\maketitle

\section{Introduction}\label{sec:intro}

When an observation does not fully resolve the state of a dynamical system, its recent history can supply additional information.
Time-delay embeddings provide this temporal context by associating each observation with a window of preceding measurements, revealing geometric and dynamical structure that may be inaccessible from a single time point \citep{takens1981_delayEmbedding,strogatz2015_nonlinearDynamicsChaos}.
This construction underlies Singular-Spectrum Analysis (SSA), which applies linear spectral decompositions to trajectory matrices \citep{Efimov1983,BroomheadKing1986,Golyandina2001}.
Nonlinear extensions, such as Kernel-SSA \citep{jemwa2006_kernelSSA}, Nonlinear-Laplacian-Spectral-Analysis (NLSA) \citep{giannakis2012_nlsa}, and Featurized Koopman Mode Decomposition (FKMD) \citep{aristoff2024_featurizingKoopman}, combine delay coordinates with kernel operators to recover nonlinear spatiotemporal patterns.

While fast SSA algorithms exploit the structured nature of trajectory matrices to avoid quadratic arithmetic and storage \citep{korobeynikov2010_fastSSA} (see Appendix~\ref{app:linearSSA}), kernelization introduces a quadratic computational bottleneck that limits the scalability of its nonlinear counterparts.
For $K=N-L+1$ delay windows of length $L$ constructed from $D$-dimensional observations, explicit kernel storage requires $O(K^2)$ memory, while independent evaluation of the delayed squared distances requires $O(K^2LD)$ arithmetic.

The mathematical connection between diffusion-kernel operators and attention mechanisms \citep{candanedo2026_attentionGeometry} motivates the adoption of computational techniques developed for efficient attention.
In particular, \textsc{FlashAttention} demonstrates how IO-aware tiling and fused reductions can substantially improve computational performance by avoiding unnecessary memory transfers and intermediate matrix materialization \citep{dao2022flashattention}.
Similar matrix-free strategies have been developed for kernel operations in libraries such as \textsc{KeOps} \citep{feydy2020_symbolicMatrices}, which avoid quadratic intermediate storage.
However, these approaches do not explicitly exploit the temporal redundancy arising from overlapping delay windows, leaving the additional arithmetic cost associated with time-delay kernels unresolved.

Let $\mathcal{R}\in\mathbb{R}^{N\times D}$ contain $N$ observations $R_i\in\mathbb{R}^{D}$, and let $L\leq N$ denote the delay-window length.
Each window contains an observation together with its $L-1$ preceding observations, yielding $K=N-L+1$ delay windows.
Let $\mathcal{H}\in\mathbb{R}^{N\times N}$ denote a matrix of pairwise linear affinities (e.g., squared Euclidean distances), and let $\mathcal{I}=\mathrm{diag}(w)$ nonnegative lag weights $w\in\mathbb{R}^{L}_{>0}$.
The corresponding time-delay affinities $\tilde{\mathcal{H}}\in\mathbb{R}^{K\times K}$ and exponential-kernel $\tilde{\mathsf{K}}\in\mathbb{R}^{K\times K}$ are given by:
\begin{align*}
\tilde{\mathcal{H}} &= \mathcal{H}\ast\mathcal{I},\\
\tilde{\mathsf{K}} &= \exp_{\odot}\left(-\beta\tilde{\mathcal{H}}\right),
\end{align*}
where $\beta>0$ is a kernel bandwidth parameter and $\exp_{\odot}$ denotes elementwise-exponentiation.
The diagonal convolution is defined by
\begin{align*}
\left(\mathcal{H}\ast\mathcal{I}\right)_{IJ}
&=\sum_{a=0}^{L-1}w_a\mathcal{H}_{I+a,J+a}.
\end{align*}
Uniform windows correspond to $w_a=1/L$, while $L=1$ recovers the conventional exponential-kernel without time-delays.
Given $Q$ right-hand sides $V\in\mathbb{R}^{K\times Q}$, the computational task is to evaluate $Y=\tilde{\mathsf{K}}V$, with matrix--vector multiplication recovered when $Q=1$.

We introduce \textsc{XGEMM} (eXpoential-GEneral Matrix Multiply), a GPU library for matrix-free Gaussian kernel products, together with a diagonal-streaming method for delay kernels that we call \emph{Fung's trick}.
The contributions are threefold:
\begin{enumerate}
\item A tiled, fused implementation of Gaussian matrix--vector and matrix--matrix products that avoids materializing the dense Gram and kernel matrices.
\item A diagonal-streaming evaluation of delayed Gram products that reuses overlapping observations, with a radix-2 filtering formulation for uniform power-of-two windows and compatible factorizable weights.
\item Numerical tests of conventional kernel products, delayed-kernel accuracy and performance, and scalability beyond the memory limits of explicitly materialized kernels.
\end{enumerate}

\section{\textsc{XGEMM}: Matrix-Free Exponential Kernel Products}
\label{sec:xgemm}

\textsc{XGEMM} evaluates exponential kernel products through tiled matrix multiplication and fused reductions without explicitly storing the kernel matrix.
We first consider the special case $L=1$ of the construction introduced in Section~\ref{sec:intro}, for which $K=N$ and $\tilde{\mathcal{H}}=\mathcal{H}$.
The computational task reduces to:
\begin{align*}
\mathsf{K} &= \exp_{\odot}(-\beta\mathcal{H}),\\
Y &= \mathsf{K}V,
\end{align*}
where $V,Y\in\mathbb{R}^{N\times Q}$.
This formulation isolates the evaluation and reduction of exponential affinities from the temporal structure exploited in Section~\ref{sec:fung}.

\subsection{Tiled Kernel Products}

Let $A$ and $B$ denote row and column tile-index sets partitioning the observations, with subscripts on arrays selecting the corresponding rows or blocks.
Following the IO-aware principles of \textsc{FlashAttention} \citep{dao2022flashattention}, the kernel is evaluated locally within each tile and immediately contracted with the corresponding right-hand sides,
\begin{align*}
\mathsf{K}_{AB} &= \exp_{\odot}(-\beta\mathcal{H}_{AB}),\\
Y_A &\mathrel{+}=\mathsf{K}_{AB}V_B.
\end{align*}
The output block $Y_A$ is accumulated over all column tiles $B$ without retaining the intermediate kernel tiles.
For Gaussian kernels, the linear affinities admit a Gram-matrix representation that avoids explicitly forming pairwise coordinate differences.
Defining $G_{ij}=R_i^{\top}R_j$ and $h_i=\|R_i\|^2$, the local computation becomes:
\begin{align*}
G_{AB} &= \mathcal{R}_A\mathcal{R}_B^{\top},\\
\mathcal{H}_{AB} &= h_A\mathbf{1}_{|B|}^{\top}
+\mathbf{1}_{|A|}h_B^{\top}-2G_{AB},\\
Y_A &\mathrel{+}=
\exp_{\odot}(-\beta\mathcal{H}_{AB})V_B.
\end{align*}
Here $\mathbf{1}_{|A|}$ and $\mathbf{1}_{|B|}$ denote vectors of ones of the indicated lengths.
The Gram evaluation, elementwise exponentiation, and contraction are performed locally, avoiding the materialization of both the full Gram and kernel matrices.
As in other matrix-free kernel-reduction methods, the quadratic storage requirement is eliminated, while the arithmetic complexity remains $O(N^2(D+Q))$\footnote{
For tile sizes $T_A=|A|$ and $T_B=|B|$, the local working storage is of order $O(T_AT_B+(T_A+T_B)(D+Q))$, excluding implementation-dependent workspace.
The input, output, right-hand sides, and observation norms require $O(N(D+Q+1))$ storage, in contrast to the additional $O(N^2)$ storage required by an explicitly materialized kernel.
}.

\subsection{Symmetric Kernel Products}

\begin{figure}[tbp]
\centering
\begingroup

\ifsttexnight
    \colorlet{xgPrimary}{sttexNeonCyan}
    \colorlet{xgSecondary}{sttexNeonMagenta}
\else
    \definecolor{xgPrimary}{HTML}{0072B2}
    \definecolor{xgSecondary}{HTML}{CC3377}
\fi

\colorlet{xgText}{sttexForeground}
\colorlet{xgTile}{sttexForeground!10!sttexBackground}
\colorlet{xgBorder}{sttexForeground!30!sttexBackground}
\colorlet{xgInactive}{sttexForeground!18!sttexBackground}
\colorlet{xgHighlight}{xgPrimary!15!sttexBackground}

\resizebox{\linewidth}{!}{%
\begin{tikzpicture}[
    font=\small,
    >=latex,
    tile/.style={
        draw=xgBorder,
        fill=xgTile,
        line width=0.35pt
    },
    inactive tile/.style={
        draw=xgInactive,
        dashed,
        line width=0.35pt
    },
    reduction box/.style={
        draw=xgPrimary,
        fill=xgHighlight,
        text=xgText,
        rounded corners=2pt,
        minimum width=2.5cm,
        minimum height=0.8cm,
        align=center,
        line width=0.6pt
    },
    flow arrow/.style={
        ->,
        draw=xgText,
        line width=0.65pt
    }
]

\def\tilespace{0.55}
\def\tilesize{0.51}

\begin{scope}[shift={(0,0)}]

    \node[font=\small\bfseries]
        at (1.65,0.85)
        {(a) Conventional};

    \foreach \i in {0,...,5}{
        \foreach \j in {0,...,5}{
            \draw[tile]
                ({\j*\tilespace},{-\i*\tilespace})
                rectangle ++(\tilesize,-\tilesize);
        }
    }

    \filldraw[
        fill=xgPrimary,
        draw=xgPrimary
    ]
        ({4*\tilespace},{-1*\tilespace})
        rectangle ++(\tilesize,-\tilesize);

    \filldraw[
        fill=xgSecondary,
        draw=xgSecondary
    ]
        ({1*\tilespace},{-4*\tilespace})
        rectangle ++(\tilesize,-\tilesize);

    \node[text=white,font=\scriptsize]
        at (2.455,-0.805) {$AB$};

    \node[text=white,font=\scriptsize]
        at (0.805,-2.455) {$BA$};

    \node at (0.805,0.25) {$A$};
    \node at (2.455,0.25) {$B$};
    \node at (-0.25,-0.805) {$A$};
    \node at (-0.25,-2.455) {$B$};

    \node[align=center]
        at (1.65,-3.70)
        {$M^2$ evaluations\\
        \scriptsize Independent tiles};

\end{scope}

\begin{scope}[shift={(4.45,0)}]

    \node[font=\small\bfseries]
        at (1.65,0.85)
        {(b) Symmetric};

    \foreach \i in {0,...,5}{
        \foreach \j in {0,...,5}{
            \ifnum\i>\j
                \draw[inactive tile]
                    ({\j*\tilespace},{-\i*\tilespace})
                    rectangle ++(\tilesize,-\tilesize);
            \else
                \draw[tile]
                    ({\j*\tilespace},{-\i*\tilespace})
                    rectangle ++(\tilesize,-\tilesize);
            \fi
        }
    }

    \filldraw[
        fill=xgPrimary,
        draw=xgPrimary
    ]
        ({4*\tilespace},{-1*\tilespace})
        rectangle ++(\tilesize,-\tilesize);

    \draw[
        draw=xgPrimary,
        fill=xgHighlight,
        dashed,
        line width=0.8pt
    ]
        ({1*\tilespace},{-4*\tilespace})
        rectangle ++(\tilesize,-\tilesize);

    \node[text=white,font=\scriptsize]
        at (2.455,-0.805) {$AB$};

    \node[text=xgPrimary,font=\scriptsize]
        at (0.805,-2.455) {$BA$};

    \draw[
        ->,
        dashed,
        draw=xgPrimary,
        line width=0.9pt
    ]
        (2.455,-1.06)
        to[out=-90,in=0]
        node[
            midway,
            above left,
            font=\scriptsize,
            text=xgPrimary
        ] {$\top$}
        (1.06,-2.455);

    \node at (0.805,0.25) {$A$};
    \node at (2.455,0.25) {$B$};
    \node at (-0.25,-0.805) {$A$};
    \node at (-0.25,-2.455) {$B$};

    \node[align=center]
        at (1.65,-3.70)
        {$M(M+1)/2$ evaluations\\
        \scriptsize Transpose reuse};

\end{scope}

\begin{scope}[shift={(3.875,-4.65)}]

    \node[font=\small\bfseries]
        at (0,0.25)
        {(c) Bidirectional reduction};

    \node[reduction box]
        (kernel) at (0,-0.65)
        {$\mathsf{K}_{AB}$\\
        \scriptsize Evaluate once};

    \node[reduction box]
        (left) at (-2.05,-2.05)
        {$\mathsf{K}_{AB}V_B$};

    \node[reduction box]
        (right) at (2.05,-2.05)
        {$\mathsf{K}_{AB}^{\top}V_A$};

    \draw[flow arrow]
        (kernel.south)
        -- ++(0,-0.25)
        -| (left.north);

    \draw[flow arrow]
        (kernel.south)
        -- ++(0,-0.25)
        -| (right.north);

    \node[align=center]
        (outA) at (-2.05,-3.00)
        {$Y_A\mathrel{+}=\mathsf{K}_{AB}V_B$};

    \node[align=center]
        (outB) at (2.05,-3.00)
        {$Y_B\mathrel{+}=\mathsf{K}_{AB}^{\top}V_A$};

    \draw[flow arrow]
        (left.south) -- (outA.north);

    \draw[flow arrow]
        (right.south) -- (outB.north);

\end{scope}

\end{tikzpicture}%
}

\endgroup

\caption{
Symmetry-aware tiled kernel products.
(a) Conventional traversal independently evaluates all kernel tiles, including transposed tile pairs.
(b) Symmetric traversal evaluates only the upper-triangular collection of tiles and reuses each computed off-diagonal tile through transposition.
(c) A single kernel tile contributes to two output blocks through bidirectional reduction, reducing redundant kernel evaluations and preserving the symmetry of the computed off-diagonal kernel blocks.
}
\label{fig:xgemm-symmetric}

\end{figure}
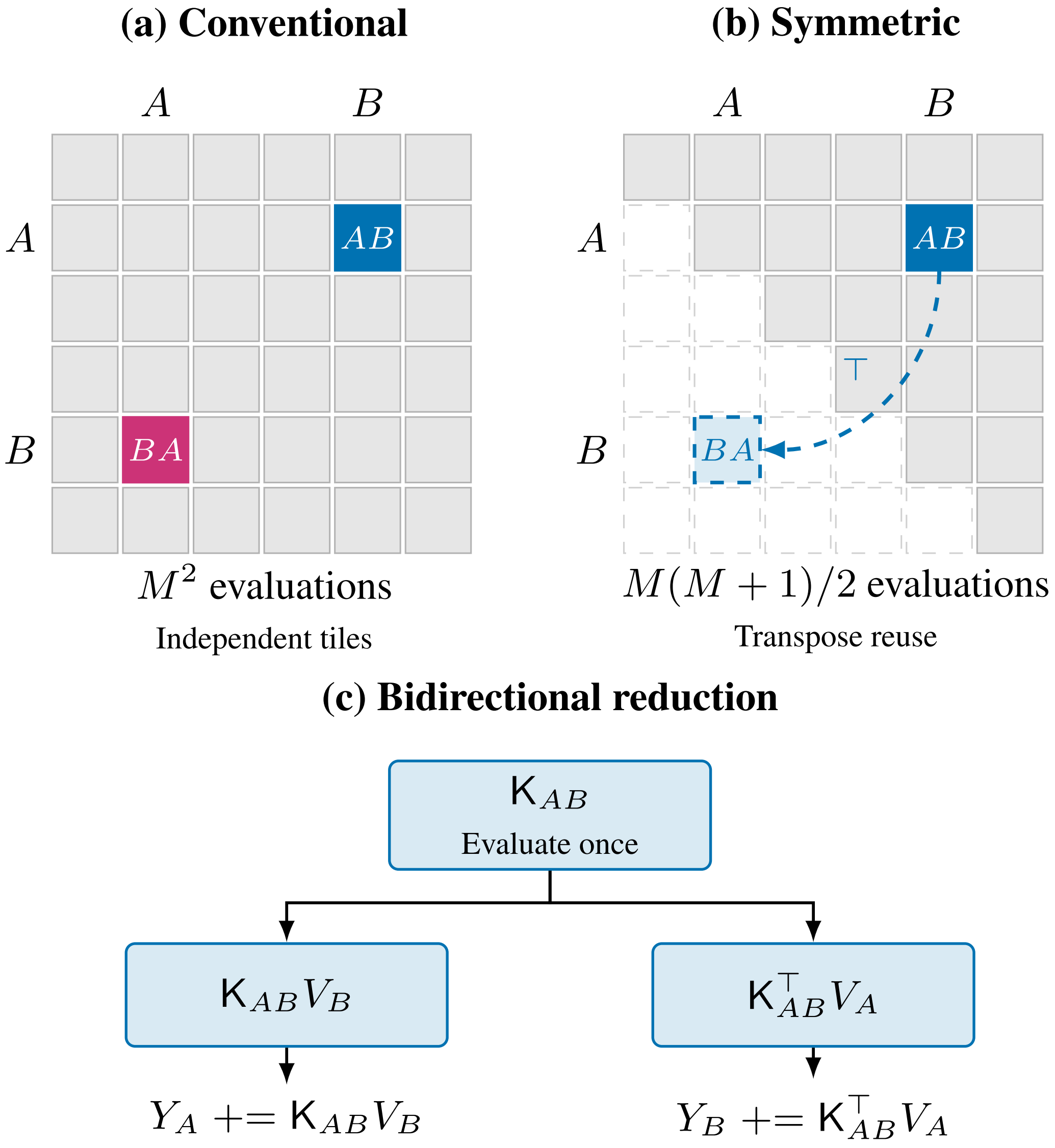

For symmetric linear affinities, $\mathcal{H}=\mathcal{H}^{\top}$, the corresponding exponential-kernel is also symmetric.
A conventional tiled evaluation nevertheless computes both $\mathsf{K}_{AB}$ and $\mathsf{K}_{BA}$ independently, despite the identity:
\begin{align*}
\mathsf{K}_{BA}=\mathsf{K}_{AB}^{\top}.
\end{align*}
This redundancy becomes increasingly expensive for large observation dimensions $D$, where the evaluation of the Gram tiles constitutes a substantial fraction of the computational cost.
For a common partition of the row and column indices, \textsc{XGEMM} exploits symmetry by traversing only the upper-triangular collection of kernel tiles, as illustrated in Fig.~\ref{fig:xgemm-symmetric}.
For each off-diagonal tile pair $A<B$, with respect to the ordering of the partition, a single kernel evaluation contributes to two output blocks,
\begin{align*}
\mathsf{K}_{AB} &= \exp_{\odot}(-\beta\mathcal{H}_{AB}),\\
Y_A &\mathrel{+}=\mathsf{K}_{AB}V_B,\\
Y_B &\mathrel{+}=\mathsf{K}_{AB}^{\top}V_A.
\end{align*}
Diagonal tiles contribute only to their corresponding output blocks,
\begin{align*}
Y_A &\mathrel{+}=
\exp_{\odot}(-\beta\mathcal{H}_{AA})V_A.
\end{align*}

For a partition containing $M$ tiles, the number of kernel-tile evaluations is reduced from $M^2$ to $M(M+1)/2$.
This asymptotically halves the arithmetic associated with the evaluation of the linear affinities and their elementwise-exponentiation.

Beyond computational efficiency, the symmetric formulation has a numerical advantage for iterative spectral methods.
Independent evaluation of transposed kernel tiles may introduce asymmetries through floating-point arithmetic, whereas reuse of a single computed tile ensures that the corresponding off-diagonal blocks are exact transposes of one another.
This property is particularly desirable in Lanczos iterations.

\section{Fung's Trick: Diagonal-Streaming Delay Kernels}
\label{sec:fung}

The matrix-free kernel products introduced in Section~\ref{sec:xgemm} eliminate the quadratic storage requirement but do not address the additional computational cost introduced by time-delay embeddings.
A direct construction of the overlapping delay tensor with shape $(K,L,D)$ requires $O(KLD)$ memory, even though consecutive windows share most of their observations.
Independent evaluation of the resulting pairwise squared distances requires $O(K^2LD)$ arithmetic.
We address this redundancy by exploiting the diagonal-convolution structure of the linear affinities prior to their nonlinear transformation.

\subsection{Diagonal Convolution}

The order of diagonal-convolution and elementwise-exponentiation is essential, with Jensen's inequality yielding:
\begin{align*}
\tilde{\mathsf K}\leq_{\odot}\mathsf K\ast\mathcal I.
\end{align*}
The two constructions correspond to weighted geometric and arithmetic means of kernel-affinities, respectively.
For Gaussian kernels, using the Gram products and observation norms introduced in Section~\ref{sec:xgemm}, the delayed squared distances can be expressed as:
\begin{align*}
\tilde G &= G\ast\mathcal I,\\
\tilde{\mathcal H}
&=\tilde h\mathbf{1}^{\top}
+\mathbf{1}\tilde h^{\top}-2\tilde G,
\end{align*}
where the delayed observation norms are given by:
\begin{align*}
\tilde h_I=\sum_{a=0}^{L-1}w_a h_{I+a}.
\end{align*}
This representation eliminates the need to explicitly construct the delay tensor and separates the temporal aggregation from the nonlinear kernel transformation.
Nevertheless, explicitly constructing the ordinary Gram matrix and its delayed counterpart retains a quadratic memory requirement.

\subsection{Fung's Trick}

Fung's trick \citep{fung2016_timingUncertainty} exploits the overlap between consecutive delay windows by reusing their shared Gram products.
For a diagonal offset $o=J-I$, define
\begin{align*}
g_o(t)&=G_{t,t+o}.
\end{align*}
The delayed Gram products then correspond to one-dimensional moving filters along the diagonals of $G$,
\begin{align*}
\tilde G_{I,I+o} &=\sum_{a=0}^{L-1}w_a g_o(I+a).
\end{align*}
For uniform lag weights, consecutive outputs can be evaluated through a sliding recurrence,
\begin{align*}
\tilde G_{I+1,I+1+o} &= \tilde G_{I,I+o}+\frac{1}{L}
\left( g_o(I+L)-g_o(I) \right).
\end{align*}
After initialization, each new delayed Gram entry therefore requires only a constant number of arithmetic operations, independently of the delay-window length.
For power-of-two windows $L=2^m$, the moving filter also admits the radix-2 factorization
\begin{align*}
\sum_{a=0}^{L-1}z^{-a}
&=\prod_{r=0}^{m-1}
\left(1+z^{-2^r}\right).
\end{align*}
The corresponding filtering cascade is given by:
\begin{align*}
u_o^{(0)}(t)&=g_o(t),\\
u_o^{(r+1)}(t)
&=u_o^{(r)}(t)+u_o^{(r)}(t-2^r),\\
\tilde G_{I,I+o}
&=\frac{1}{L}u_o^{(m)}(I+L-1).
\end{align*}
The radix formulation requires $O(\log L)$ arithmetic per streamed sample and extends naturally to compatible factorizable lag weights.
Diagonal reuse thus reduces the arithmetic associated with overlapping delay windows without independently evaluating every delayed inner product.
However, applying Fung's trick to explicitly materialized Gram matrices does not resolve the quadratic memory requirement.

\subsection{Tiled Evaluation}

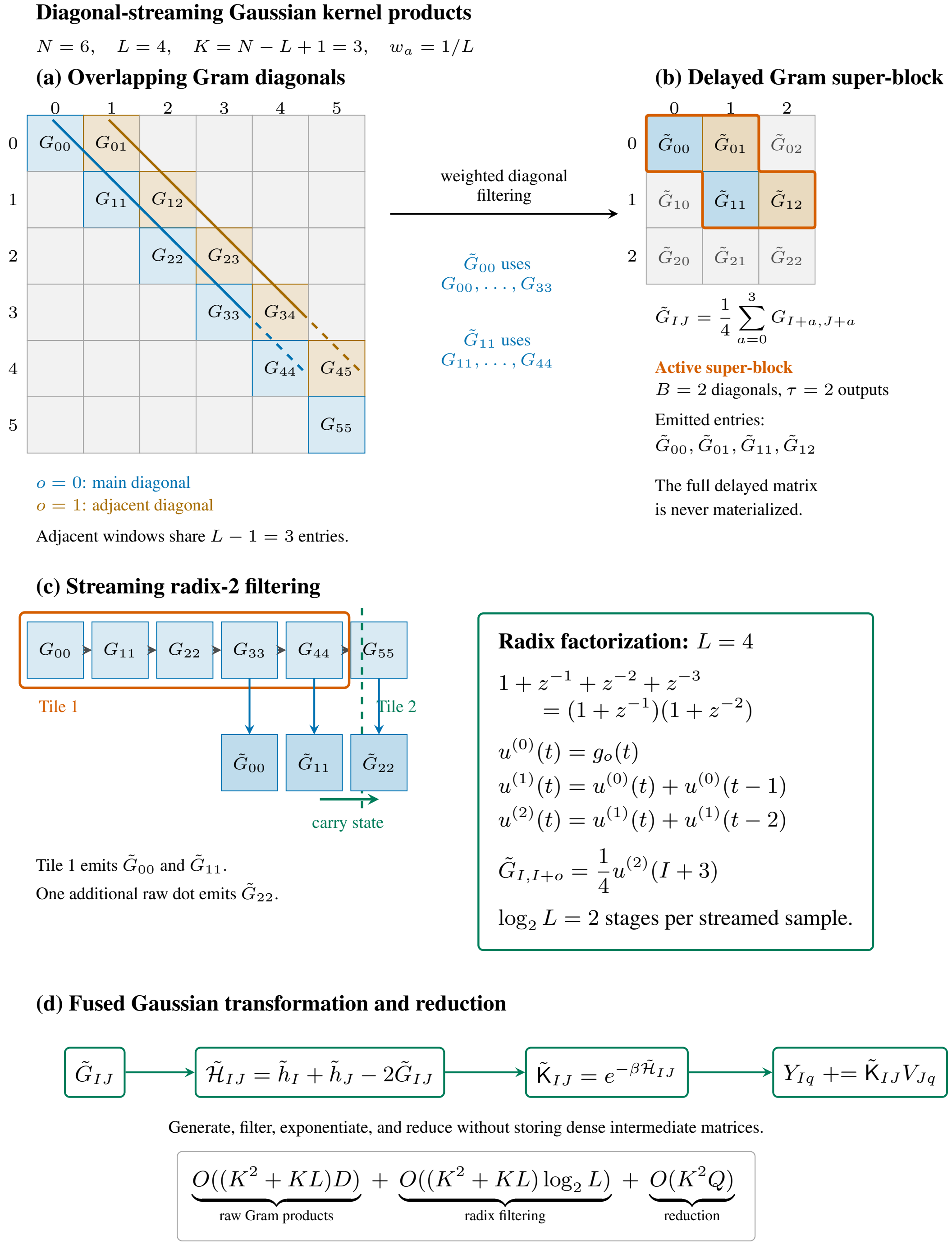
\begin{figure*}[t]
\centering
\begingroup

\colorlet{fungbg}{white}
\colorlet{fungfg}{black}
\definecolor{fungblue}{HTML}{0072B2}
\definecolor{fungorange}{HTML}{A66B00}
\definecolor{funggreen}{HTML}{007D5A}
\definecolor{fungred}{HTML}{D55E00}
\makeatletter
\@ifundefined{ifsttexnight}{}{
    \colorlet{fungbg}{sttexBackground}
    \colorlet{fungfg}{sttexForeground}
    \ifsttexnight
        \definecolor{fungblue}{HTML}{00CDE8}
        \definecolor{fungorange}{HTML}{FCEE09}
        \definecolor{funggreen}{HTML}{00DFA2}
        \definecolor{fungred}{HTML}{FF9933}
    \fi
}
\makeatother
\colorlet{funggrid}{fungfg!35!fungbg}
\colorlet{fungmuted}{fungfg!70!fungbg}
\color{fungfg}

\resizebox{\textwidth}{!}{%
\begin{tikzpicture}[
    x=8mm,
    y=8mm,
    font=\small,
    text=fungfg,
    cell/.style={
        draw=funggrid,
        line width=0.35pt,
        minimum width=8mm,
        minimum height=8mm,
        inner sep=0pt,
        outer sep=0pt,
        font=\scriptsize
    },
    rawzero/.style={
        cell,
        draw=fungblue,
        fill=fungblue!15!fungbg
    },
    rawone/.style={
        cell,
        draw=fungorange,
        fill=fungorange!18!fungbg
    },
    inactive/.style={
        cell,
        fill=fungfg!5!fungbg,
        text=fungmuted
    },
    outputzero/.style={
        cell,
        draw=fungblue,
        fill=fungblue!25!fungbg
    },
    outputone/.style={
        cell,
        draw=fungorange,
        fill=fungorange!25!fungbg
    },
    heading/.style={
        font=\small\bfseries,
        anchor=west
    },
    note/.style={
        font=\scriptsize,
        anchor=west,
        align=left
    },
    flow/.style={
        ->,
        line width=0.75pt,
        >=stealth
    },
    operation/.style={
        draw=funggreen,
        rounded corners=2pt,
        line width=0.75pt,
        minimum height=7mm,
        inner sep=4pt,
        font=\small,
        align=center
    }
]

\node[heading] at (0,1.55)
    {Diagonal-streaming Gaussian kernel products};

\node[note] at (0,0.95)
    {$N=6,\quad L=4,\quad K=N-L+1=3,\quad w_a=1/L$};

\begin{scope}[shift={(0,0)}]

\node[heading] at (0,0.40)
    {(a) Overlapping Gram diagonals};

\foreach \j in {0,...,5}{
    \node[font=\scriptsize] at ({\j+0.5},-0.12) {$\j$};
}

\foreach \i in {0,...,5}{
    \node[font=\scriptsize] at (-0.25,{-\i-0.75}) {$\i$};
}

\foreach \i in {0,...,5}{
    \foreach \j in {0,...,5}{
        \pgfmathtruncatemacro{\offset}{\j-\i}
        \ifnum\offset=0
            \node[rawzero] at ({\j+0.5},{-\i-0.75})
                {$G_{\i\j}$};
        \else
            \ifnum\offset=1
                \node[rawone] at ({\j+0.5},{-\i-0.75})
                    {$G_{\i\j}$};
            \else
                \node[inactive] at ({\j+0.5},{-\i-0.75}) {};
            \fi
        \fi
    }
}

\draw[fungblue,line width=1pt]
    (0.45,-0.33) -- (3.92,-3.80);

\draw[fungblue,line width=1pt,dashed]
    (1.45,-1.33) -- (4.92,-4.80);

\draw[fungorange,line width=1pt]
    (1.45,-0.33) -- (4.92,-3.80);

\draw[fungorange,line width=1pt,dashed]
    (2.45,-1.33) -- (5.92,-4.80);

\node[note,text=fungblue] at (0,-6.80)
    {$o=0$: main diagonal};

\node[note,text=fungorange] at (0,-7.20)
    {$o=1$: adjacent diagonal};

\node[note] at (0,-7.75)
    {Adjacent windows share $L-1=3$ entries.};

\end{scope}

\begin{scope}[shift={(11.0,0)}]

\node[heading] at (0,0.40)
    {(b) Delayed Gram super-block};

\foreach \j in {0,...,2}{
    \node[font=\scriptsize] at ({\j+0.5},-0.12) {$\j$};
}

\foreach \i in {0,...,2}{
    \node[font=\scriptsize] at (-0.25,{-\i-0.75}) {$\i$};
}

\foreach \i in {0,...,2}{
    \foreach \j in {0,...,2}{
        \pgfmathtruncatemacro{\offset}{\j-\i}
        \ifnum\i<2
            \ifnum\offset=0
                \node[outputzero] at ({\j+0.5},{-\i-0.75})
                    {$\tilde G_{\i\j}$};
            \else
                \ifnum\offset=1
                    \node[outputone] at ({\j+0.5},{-\i-0.75})
                        {$\tilde G_{\i\j}$};
                \else
                    \node[inactive] at ({\j+0.5},{-\i-0.75})
                        {$\tilde G_{\i\j}$};
                \fi
            \fi
        \else
            \node[inactive] at ({\j+0.5},{-\i-0.75})
                {$\tilde G_{\i\j}$};
        \fi
    }
}

\draw[fungred,line width=1.1pt,rounded corners=1pt]
    (0,-0.25) -- (2,-0.25) -- (2,-1.25)
    -- (3,-1.25) -- (3,-2.25)
    -- (1,-2.25) -- (1,-1.25)
    -- (0,-1.25) -- cycle;

\node[note] at (0,-3.85)
    {$\displaystyle
      \tilde G_{IJ}=\frac14\sum_{a=0}^{3}G_{I+a,J+a}$};

\node[note,text=fungred] at (0,-4.75)
    {\textbf{Active super-block}};

\node[note] at (0,-5.15)
    {$B=2$ diagonals, $\tau=2$ outputs};

\node[note] at (0,-5.65)
    {Emitted entries:};

\node[note] at (0,-6.10)
    {$\tilde G_{00},\tilde G_{01},
      \tilde G_{11},\tilde G_{12}$};

\node[note] at (0,-6.85)
    {The full delayed matrix};

\node[note] at (0,-7.25)
    {is never materialized.};

\end{scope}

\draw[flow]
    (6.45,-2.00) -- (10.50,-2.00)
    node[midway,above,font=\scriptsize,align=center]
    {weighted diagonal\\filtering};

\node[note,text=fungblue,anchor=center,align=center]
    at (8.35,-3.05)
    {$\tilde G_{00}$ uses\\
     $G_{00},\ldots,G_{33}$};

\node[note,text=fungblue,anchor=center,align=center]
    at (8.35,-4.40)
    {$\tilde G_{11}$ uses\\
     $G_{11},\ldots,G_{44}$};

\begin{scope}[shift={(0,-9.10)}]

\node[heading] at (0,0.45)
    {(c) Streaming radix-2 filtering};

\foreach \i in {0,...,5}{
    \node[rawzero] (g\i) at ({0.5+1.15*\i},-0.65)
        {$G_{\i\i}$};
}

\foreach \i in {0,...,4}{
    \pgfmathtruncatemacro{\nexti}{\i+1}
    \draw[flow,fungmuted] (g\i.east) -- (g\nexti.west);
}

\draw[fungred,line width=1pt,rounded corners=2pt]
    (-0.13,0.02) rectangle (5.72,-1.32);

\node[note,text=fungred] at (0.05,-1.65)
    {Tile 1};

\draw[funggreen,dashed,line width=1pt]
    (5.95,0.10) -- (5.95,-3.55);

\node[note,text=funggreen] at (6.05,-1.65)
    {Tile 2};

\node[outputzero] (s0) at (3.95,-2.65)
    {$\tilde G_{00}$};

\node[outputzero] (s1) at (5.10,-2.65)
    {$\tilde G_{11}$};

\node[outputzero] (s2) at (6.25,-2.65)
    {$\tilde G_{22}$};

\draw[flow,fungblue] (g3.south) -- (s0.north);
\draw[flow,fungblue] (g4.south) -- (s1.north);
\draw[flow,fungblue] (g5.south) -- (s2.north);

\draw[flow,funggreen,line width=1pt]
    (5.20,-3.30) -- (6.25,-3.30);

\node[note,text=funggreen,anchor=center] at (5.70,-3.75)
    {carry state};

\node[note] at (0,-4.45)
    {Tile 1 emits $\tilde G_{00}$ and $\tilde G_{11}$.};

\node[note] at (0,-4.95)
    {One additional raw dot emits $\tilde G_{22}$.};

\node[
    draw=funggreen,
    rounded corners=2pt,
    line width=0.8pt,
    inner sep=8pt,
    anchor=north west,
    align=left,
    font=\small
] at (8.00,0.02) {
    \textbf{Radix factorization: $L=4$}\\[2mm]
    $1+z^{-1}+z^{-2}+z^{-3}$\\
    $\qquad=(1+z^{-1})(1+z^{-2})$\\[2mm]
    $u^{(0)}(t)=g_o(t)$\\[1mm]
    $u^{(1)}(t)=u^{(0)}(t)+u^{(0)}(t-1)$\\[1mm]
    $u^{(2)}(t)=u^{(1)}(t)+u^{(1)}(t-2)$\\[2mm]
    $\displaystyle
      \tilde G_{I,I+o}=\frac14u^{(2)}(I+3)$\\[2mm]
    $\log_2L=2$ stages per streamed sample.
};

\end{scope}

\begin{scope}[shift={(0,-16.60)}]

\node[heading] at (0,0.55)
    {(d) Fused Gaussian transformation and reduction};

\node[operation] (gram) at (1.20,-0.65)
    {$\tilde G_{IJ}$};

\node[operation] (dist) at (5.20,-0.65)
    {$\tilde{\mathcal H}_{IJ}
      =\tilde h_I+\tilde h_J-2\tilde G_{IJ}$};

\node[operation] (kernel) at (10.30,-0.65)
    {$\tilde{\mathsf K}_{IJ}
      =e^{-\beta\tilde{\mathcal H}_{IJ}}$};

\node[operation] (reduce) at (14.80,-0.65)
    {$Y_{Iq}\mathrel{+}=
      \tilde{\mathsf K}_{IJ}V_{Jq}$};

\draw[flow,funggreen] (gram.east) -- (dist.west);
\draw[flow,funggreen] (dist.east) -- (kernel.west);
\draw[flow,funggreen] (kernel.east) -- (reduce.west);

\node[note,anchor=center] at (7.80,-1.65)
    {Generate, filter, exponentiate, and reduce without storing dense intermediate matrices.};

\end{scope}

\node[
    draw=funggrid,
    rounded corners=2pt,
    inner sep=6pt,
    align=center,
    font=\small
] at (7.80,-19.45) {
    $\underbrace{
        O((K^2+KL)D)
    }_{\text{raw Gram products}}
    \;+\;
    \underbrace{
        O((K^2+KL)\log_2L)
    }_{\text{radix filtering}}
    \;+\;
    \underbrace{
        O(K^2Q)
    }_{\text{reduction}}$
};

\end{tikzpicture}%
}

\endgroup

\caption{
Diagonal-streaming evaluation of time-delay Gaussian kernel products.
(a) Consecutive delay windows reuse entries along the same diagonal of the ordinary Gram matrix.
(b) An active super-block comprises output positions from several neighboring diagonals.
(c) A radix-2 filtering cascade carries intermediate state across tile boundaries, avoiding independent evaluation of overlapping windows.
(d) Each emitted delayed Gram entry is transformed into a Gaussian affinity and immediately accumulated into the output.
Neither the ordinary Gram matrix, delayed Gram matrix, delayed squared-distance matrix, nor Gaussian kernel matrix is materialized.
The uniform window with $L=4$ illustrates the construction, which also accommodates compatible radix-factorizable lag weights.
}
\label{fig:fung-streaming-nlsa}
\end{figure*}

To eliminate quadratic intermediate storage, we combine Fung's trick with the matrix-free tiled evaluation introduced in Section~\ref{sec:xgemm}.
Rather than constructing the ordinary Gram matrix, \textsc{XGEMM} generates its entries on demand and propagates the intermediate states of the diagonal filters across successive tiles.
The delayed Gram products are combined with the corresponding delayed observation norms, followed by elementwise exponentiation and immediate contraction with the right-hand sides,
\begin{align*}
Y_A &\mathrel{+}=\exp_{\odot}\left(-\beta\tilde{\mathcal H}_{AB}\right)V_B.
\end{align*}
Neither $G$, $\tilde G$, $\tilde{\mathcal H}$, nor $\tilde{\mathsf K}$ is explicitly materialized as a dense matrix.
Processing the full delayed kernel requires $K^2+(2K-1)(L-1)$ raw Gram samples, yielding the arithmetic complexity:
\begin{align*}
O\left((K^2+KL)(D+\log L)+K^2Q\right)
\end{align*}
for the radix formulation, compared with $O(K^2LD+K^2Q)$ for independently evaluated delayed distances.
The arithmetic improvement follows from diagonal reuse, whereas the tiled implementation eliminates the quadratic intermediate storage requirement.
The remaining quadratic pairwise interactions are distributed across parallel GPU computations.
Figure~\ref{fig:fung-streaming-nlsa} illustrates the diagonal-streaming construction and its integration into matrix-free kernel products.

\begingroup
\colorlet{fungfg}{.}
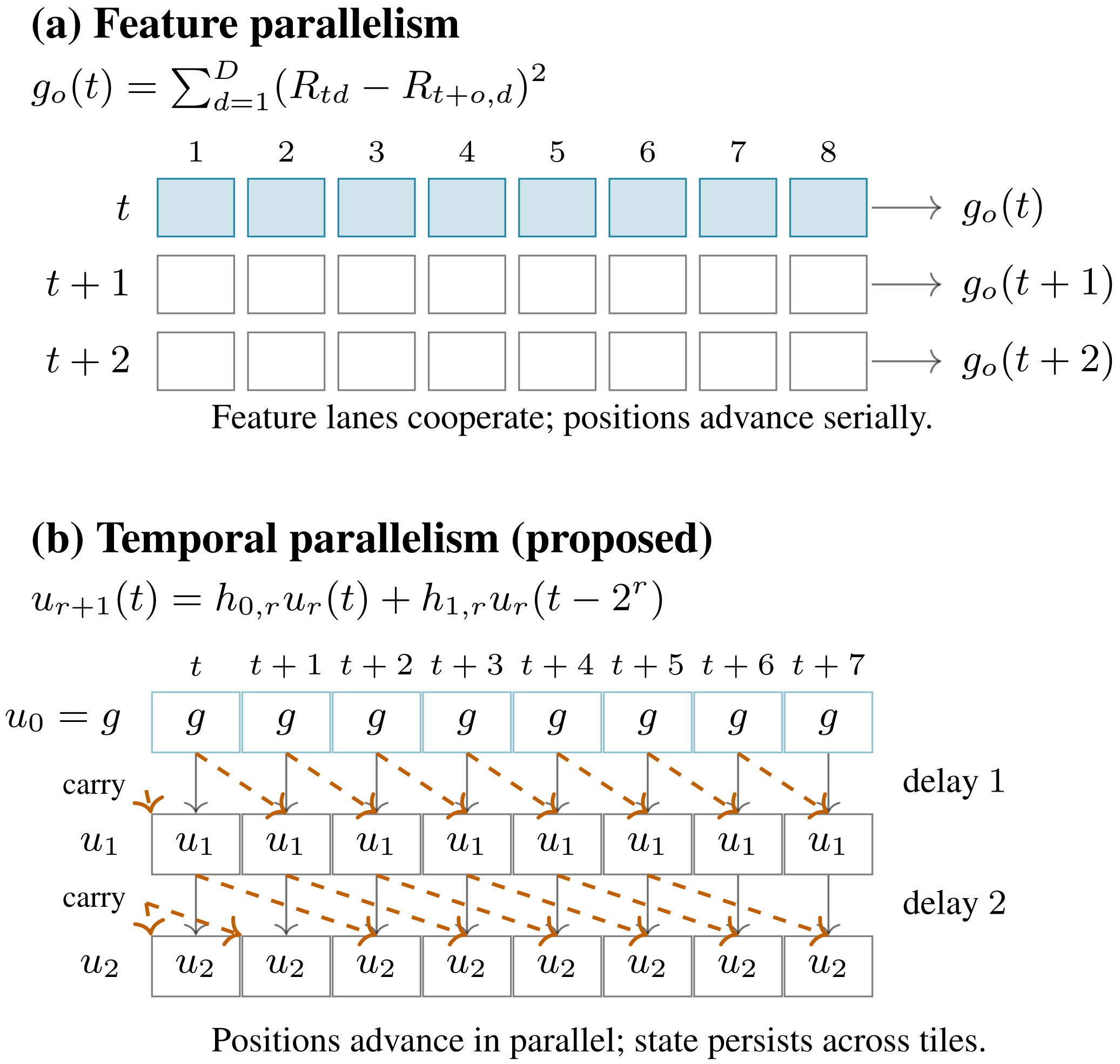
\begin{figure}[t]
\centering
\colorlet{fungblue}{cyan!60!fungfg}
\colorlet{fungorange}{orange!75!fungfg}
\resizebox{\linewidth}{!}{%
\begin{tikzpicture}[x=0.72cm,y=0.72cm,font=\small,
  every node/.style={text=fungfg},
  cell/.style={draw=fungfg,draw opacity=.5,minimum width=.61cm,minimum height=.46cm,inner sep=0pt},
  active/.style={cell,fill=fungblue,fill opacity=.22,draw=fungblue,draw opacity=1},
  stage/.style={cell,minimum width=.70cm,minimum height=.48cm},
  direct/.style={->,draw=fungfg,draw opacity=.55,line width=.45pt},
  delay/.style={->,draw=fungorange,line width=.85pt,dashed}]
\node[anchor=west,font=\bfseries] at (0,0) {(a) Feature parallelism};
\node[anchor=west] at (0,-.65) {$g_o(t)=\sum_{d=1}^{D}(R_{td}-R_{t+o,d})^2$};
\foreach \j in {0,...,7}{
  \pgfmathtruncatemacro{\dd}{\j+1}
  \node[font=\scriptsize] at (2+\j,-1.38) {$\dd$};
  \foreach \i in {0,...,2}{
    \ifnum\i=0
      \node[active] (a\i-\j) at (2+\j,-2-.85*\i) {};
    \else
      \node[cell] (a\i-\j) at (2+\j,-2-.85*\i) {};
    \fi
  }
}
\foreach \i/\lab in {0/t,1/{t+1},2/{t+2}}{
  \node[anchor=east] at (1.45,-2-.85*\i) {$\lab$};
  \draw[direct] (9.48,-2-.85*\i) -- (10.25,-2-.85*\i);
  \node[anchor=west] at (10.3,-2-.85*\i) {$g_o(\lab)$};
}
\node[font=\footnotesize,anchor=west] at (2,-4.35) {Feature lanes cooperate; positions advance serially.};
\begin{scope}[yshift=-4.1cm]
\node[anchor=west,font=\bfseries] at (0,0) {(b) Temporal parallelism (proposed)};
\node[anchor=west] at (0,-.65) {$u_{r+1}(t)=h_{0,r}u_r(t)+h_{1,r}u_r(t-2^r)$};
\foreach \j in {0,...,7}{
  \ifnum\j=0 \node[font=\scriptsize] at (2+\j,-1.38) {$t$};
  \else \node[font=\scriptsize] at (2+\j,-1.38) {$t+\j$}; \fi
  \node[stage,draw=fungblue] (b0-\j) at (2+\j,-2) {$g$};
  \node[stage] (b1-\j) at (2+\j,-3.35) {$u_1$};
  \node[stage] (b2-\j) at (2+\j,-4.7) {$u_2$};
  \draw[direct] (b0-\j.south) -- (b1-\j.north);
  \draw[direct] (b1-\j.south) -- (b2-\j.north);
}
\foreach \j in {1,...,7}{
  \pgfmathtruncatemacro{\prev}{\j-1}
  \draw[delay] (b0-\prev.south) -- (b1-\j.north);
}
\foreach \j in {2,...,7}{
  \pgfmathtruncatemacro{\prev}{\j-2}
  \draw[delay] (b1-\prev.south) -- (b2-\j.north);
}
\node[anchor=east] at (1.35,-2) {$u_0=g$};
\node[anchor=east] at (1.35,-3.35) {$u_1$};
\node[anchor=east] at (1.35,-4.7) {$u_2$};
\node[font=\footnotesize,align=left,anchor=west] at (9.65,-2.68) {delay $1$};
\node[font=\footnotesize,align=left,anchor=west] at (9.65,-4.03) {delay $2$};
\draw[delay] (1.45,-2.75) -- (b1-0.north west);
\draw[delay] (1.45,-4.0) -- (b2-0.north west);
\draw[delay] (1.45,-4.0) -- (b2-1.north west);
\node[font=\scriptsize,anchor=east] at (1.4,-2.75) {carry};
\node[font=\scriptsize,anchor=east] at (1.4,-4.0) {carry};
\node[font=\footnotesize,anchor=west] at (2,-5.55) {Positions advance in parallel; state persists across tiles.};
\end{scope}
\end{tikzpicture}%
}
\caption{Alternative parallelization strategies for diagonal-streaming evaluation of delayed Gaussian kernel products. (a) Feature-parallel evaluation of the raw squared-distance sequence $g_o(t)=\mathcal{H}_{t,t+o}$, with offset $o=J-I$. Each subwarp cooperates over features and advances sequentially along its diagonal. (b) Proposed temporal-parallel evaluation of the radix-2 cascade, with $u_0(t)=g_o(t)$. Solid arrows denote same-position inputs and dashed arrows denote delayed inputs, including carry values from preceding tiles. Only the first two radix stages and eight illustrative lanes are shown. Neither strategy requires a dense distance or affinity matrix.}
\label{fig:fung-parallelism}
\end{figure}
\endgroup

In the following experiments, we examine the numerical accuracy, computational performance, and memory scalability of these formulations using an NVIDIA RTX PRO 6000 Blackwell GPU (hereafter RTX6000).

\section{Experiment 1: Gaussian Kernel Products}\label{sec:experiment1}

We first consider $L=1$ to assess the numerical accuracy and scalability of \textsc{XGEMM} independently of Fung's trick.
We compare matrix--vector and matrix--matrix products against \textsc{KeOps}, including both the ordinary and symmetry-aware implementations of \textsc{XGEMM}.
All implementations evaluate the full Gaussian kernel product without low-rank approximations or explicit kernel materialization.\footnote{
The experiments use \textsc{XGEMM} v0.3.0 on an RTX6000.
The entries of $\mathcal{R}$ and $V$ are sampled independently from a standard normal distribution and represented in \texttt{FP32}.
Unless otherwise specified, $D=16$, $\beta=(2D)^{-1}$, and $Q\in\{1,8\}$.
The symmetry-aware implementation is benchmarked for $Q=1$ only, while the \textsc{KeOps} baseline uses \texttt{FP32} inputs and block-sum reduction.
}

\paragraph{Numerical accuracy.}
We quantify numerical accuracy through the relative output error
\begin{align*}
\varepsilon_{\mathrm{rel}}
&=\frac{\|Y-Y_{\mathrm{ref}}\|_F}{\|Y_{\mathrm{ref}}\|_F},
\end{align*}
where $Y_{\mathrm{ref}}$ is an independently evaluated reference obtained using direct coordinate differences rather than the Gram representation of Section~\ref{sec:xgemm}.
All implementations operate on identical \texttt{FP32} inputs, which are promoted to \texttt{FP64} for the reference computation.\footnote{
The reference is evaluated using \textsc{NumPy}.
The accuracy sweep uses $N\in\{128,257,512,1024,2048,4096\}$ and five random seeds.
Additional tests vary $\beta$ by factors of $0.1$ and $10$, duplicate observations, introduce near-coincident observations, and translate all observations by a common vector.
The maximum absolute output error is also recorded.
}
The first column of Figure~\ref{fig:experiment1-summary} reports the relative output errors for matrix--vector and matrix--matrix products.

\paragraph{Computational performance.}
We examine the runtime scaling with the number of observations $N$ at fixed observation dimension $D$ and right-hand-side width $Q$, corresponding to the $O(N^2(D+Q))$ arithmetic complexity established in Section~\ref{sec:xgemm}.
Of particular interest is the reduction in runtime obtained by exploiting kernel symmetry, which decreases the number of kernel evaluations without changing the asymptotic arithmetic complexity.
Runtime is measured after warm-up with GPU synchronization, excluding initialization, compilation, and data-transfer overheads.\footnote{
The size sweep uses $N=2^7,\ldots,2^{20}$, with each method and configuration executed in an independent process.
Reported runtimes correspond to the median of 12 evaluations following three warm-up calls.
Supplementary experiments examine the dependence on $D$ and the numerical preservation of self-adjointness.
}
The second column of Figure~\ref{fig:experiment1-summary} reports the measured execution times.

\paragraph{Memory scalability.}
We examine the device-memory footprint as a function of $N$ to assess the linear storage scaling of the matrix-free implementations.
For comparison, the storage requirement of an explicitly materialized kernel is $O(bN^2)$ where $b$ denotes the number of bytes per kernel entry.
Memory consumption is measured independently of runtime by sampling the device-memory footprint relative to its pre-initialization baseline.\footnote{
Device memory is sampled using the NVIDIA Management Library (NVML).
The resulting peak memory measurements are therefore sampled estimates rather than exact allocation traces.
The dense-kernel reference assumes \texttt{FP32} storage, corresponding to $b=4$ bytes.
}
The third column of Figure~\ref{fig:experiment1-summary} compares the measured peak device memory against the theoretical dense-kernel storage requirement.

\input{figures/experiment1_summary.tex}

\section{Experiment 2: Time-Delay Gaussian Kernels}\label{sec:experiment2}

We now examine the computational benefits of Fung's trick by comparing three mathematically equivalent evaluations of time-delay Gaussian kernel products: diagonal-streaming \textsc{XGEMM}, ordinary \textsc{XGEMM} applied to explicitly weighted Hankel embeddings, and a reuse-aware dense \textsc{JAX} implementation.
The ordinary implementation avoids kernel materialization but does not exploit temporal redundancy, whereas the dense implementation exploits diagonal reuse but retains quadratic intermediate storage.
The diagonal-streaming implementation combines both advantages, avoiding explicit Hankelization and kernel materialization while exploiting temporal redundancy.\footnote{
As in Experiment~1, $D=16$, $Q\in\{1,8\}$, and $\beta=(2D)^{-1}$.
The principal sweeps use normalized asymmetric radix-factorizable lag weights.
}

\paragraph{Numerical accuracy.}
We assess the numerical fidelity of the three formulations using the relative output error defined in Section~\ref{sec:experiment1}.
The independent reference evaluates weighted delay distances through FFT-based correlations rather than the radix-factorized recurrence of Section~\ref{sec:fung}, and is cross-validated against direct coordinate differences.
The first column of Figure~\ref{fig:experiment2-scaling} shows that all three formulations achieve comparable numerical accuracy, with the diagonal-streaming implementation consistently exhibiting lower median relative errors across the tested configurations.\footnote{
The reference is evaluated in \texttt{FP64}, while the benchmark implementations use \texttt{FP32}.
The accuracy sweep uses $L=128$, $K\in\{128,257,512,1024,2048,4096\}$, and five random seeds.
Additional robustness tests vary the bandwidth, lag weights, and observation configurations.
Selected output rows are independently validated against the reference at larger problem sizes.
}

\paragraph{Computational performance.}
We examine the runtime scaling with the number of delay windows $K$ at fixed delay length $L$, observation dimension $D$, and right-hand-side width $Q$.
Although all three formulations retain quadratic arithmetic complexity in $K$, the diagonal-streaming and dense implementations reduce the arithmetic associated with overlapping delay windows.
The second column of Figure~\ref{fig:experiment2-scaling} demonstrates the computational advantage of diagonal reuse over ordinary kernel evaluation on explicit Hankel embeddings.
While the dense implementation remains competitive at smaller problem sizes, diagonal streaming extends the computation beyond the resource limits of the dense formulation.\footnote{
The size sweep uses $L=128$ and $K=2^7,\ldots,2^{22}$.
Baseline configurations exceeding predefined computational or memory budgets are excluded.
The number of warm-up calls and timed evaluations is progressively reduced at larger problem sizes, with single measurements at the largest sizes.
Hankel embedding construction, compilation, and host-to-device transfers are excluded from the timed kernel products.
}

\paragraph{Memory scalability.}
We examine the device-memory footprint to assess the storage benefits of diagonal streaming.
The storage requirements associated with an explicitly materialized kernel $O(bK^2)$ and an explicitly constructed Hankel embedding $O(bKLD)$ are, respectively, where $b$ denotes the number of bytes per stored entry.
Although both matrix-free implementations eliminate quadratic kernel storage, the ordinary implementation retains the additional storage associated with explicit Hankelization.
The third column of Figure~\ref{fig:experiment2-scaling} demonstrates the substantially smaller memory footprint of the diagonal-streaming implementation at large problem sizes.\footnote{
Device memory is sampled using the NVIDIA Management Library (NVML) relative to the pre-initialization baseline, including memory associated with embedding construction and other setup operations.
The theoretical storage references assume \texttt{FP32}, corresponding to $b=4$ bytes.
}

\paragraph{Delay-length scalability.}
To isolate the computational benefit of Fung's trick, we examine the dependence on the delay-window length $L$ while holding the number of delay windows $K$ fixed.
The arithmetic complexities of ordinary kernel evaluation and diagonal streaming are, respectively,
\begin{align*}
\mathcal{C}_{\mathrm{ordinary}}
&=\mathcal{O}\left(K^2(LD+Q)\right),\\
\mathcal{C}_{\mathrm{Fung}}
&=\mathcal{O}\left((K^2+KL)(D+\log_2 L)+K^2Q\right).
\end{align*}
In the regime $L\ll K$, the diagonal-streaming formulation reduces the linear dependence on $L$ to a logarithmic contribution,
\begin{align*}
\mathcal{C}_{\mathrm{Fung}}
&=\mathcal{O}\left(K^2(D+Q+\log_2 L)\right).
\end{align*}
Asymmetric radix-factorizable lag weights are used to distinguish this construction from the constant-time sliding-sum recurrence available for uniform windows.
Figure~\ref{fig:experiment2-length} shows an approximately affine dependence of runtime on $\log_2 L$ over most of the measured range, consistent with the predicted arithmetic scaling, with deviations at the largest delay lengths.
Moreover, the measured memory footprint remains nearly independent of $L$, in contrast to the linear growth in storage associated with explicit Hankelization.
Together, these results demonstrate the computational and memory advantages of diagonal streaming for long delay windows.\footnote{
The delay-length sweep uses $K=2^{20}$ and $L=2^1,\ldots,2^{10}$, with $N=K+L-1$.
Runtime is displayed on a linear ordinate against a base-two logarithmic delay axis.
The theoretical arithmetic guide is illustrative rather than a fit to the measured runtimes.
Baseline configurations exceeding the predefined resource budgets are excluded rather than extrapolated.
}

\input{figures/experiment2_scaling.tex}
\begingroup
\makeatletter
\@ifclassloaded{revtex4-2}{\let\xgemmIfLandscape\iffalse}{\@ifpackageloaded{pdflscape}{\let\xgemmIfLandscape\iftrue}{\let\xgemmIfLandscape\iffalse}}
\xgemmIfLandscape
  \clearpage
  \if@twocolumn
    \def\xgemmRestoreColumns{\twocolumn}
    \onecolumn
  \else
    \def\xgemmRestoreColumns{}
  \fi
  \begin{landscape}
  \begin{figure}[p]
\else
  \PackageWarningNoLine{xgemm}{Landscape unavailable for this preamble/class; using full-width figure}
  \begin{figure*}[p]
\fi
\centering
\definecolor{plot0072B2}{HTML}{0072B2}
\definecolor{plot666666}{HTML}{666666}
\definecolor{plotE69F00}{HTML}{E69F00}
\ifsttexnight
\colorlet{plot0072B2}{sttexNeonCyan}
\colorlet{plotE69F00}{sttexNeonAmber}
\fi
\resizebox{\linewidth}{!}{%
\begin{minipage}{16cm}
\centering
\small
\noindent\makebox[\linewidth][c]{\mbox{\tikz[baseline=-.5ex]{\draw[color=plotE69F00,solid,line width=0.8pt] plot[mark=square*,mark size=1.5pt] coordinates {(0,0) (.25,0) (.5,0)};} \textsc{XGEMM} (Fung)}\quad \mbox{\tikz[baseline=-.5ex]{\draw[color=plot0072B2,solid,line width=0.8pt] plot[mark=*,mark size=1.5pt] coordinates {(0,0) (.25,0) (.5,0)};} \textsc{XGEMM} (RBF)}}\par
\noindent\makebox[\linewidth][c]{\mbox{\tikz[baseline=-.5ex]{\draw[sttex guide,dotted] (0,0)--(.5,0);} $D+Q+\log_2 L$ guide}\quad \mbox{\tikz[baseline=-.5ex]{\draw[sttex guide,dotted] (0,0)--(.5,0);} $4KLD$ bytes}}\par
\vspace{.25cm}
\begin{tikzpicture}
\begin{groupplot}[group style={group name=xg,group size=2 by 2,horizontal sep=1.65cm,vertical sep=1.05cm},
scale only axis,width=5.5cm,height=4.5cm,xmode=log,log basis x=2,ymode=log,grid=major,major grid style={draw=sttexPlotMajorGrid},tick align=outside,minor x tick num=0,
tick label style={font=\small},label style={font=\small},title style={font=\normalsize},unbounded coords=discard]
\nextgroupplot[xmin=1.37554181814,xmax=1488.86785774,ymin=0,ymax=69286.5260725,ylabel={Latency (ms)},xtick={2,8,32,128,512},xticklabels={$2^{1}$,$2^{3}$,$2^{5}$,$2^{7}$,$2^{9}$},ymode=normal,title={Runtime},xticklabels=\empty]
\addplot+[sttex guide,dotted,forget plot] coordinates {(2,11766.615709) (4,12420.3165817) (8,13074.0174544) (16,13727.7183272) (32,14381.4191999) (64,15035.1200726) (128,15688.8209453) (256,16342.5218181) (512,16996.2226908) (1024,17649.9235635)};
\addplot+[color=plotE69F00,mark=square*,mark size=1.6pt,line width=0.8pt,solid,forget plot] coordinates {(2,11766.615709) (4,12833.367145) (8,14098.1231725) (16,15147.176741) (32,16284.0973155) (64,17416.1037855) (128,18588.5486365) (256,19876.9639705) (512,21469.343232) (1024,28952.451176)};
\addplot+[color=plot0072B2,mark=*,mark size=1.6pt,line width=0.8pt,solid,forget plot] coordinates {(2,2132.7650515)};
\nextgroupplot[xmin=1.37554181814,xmax=1488.86785774,ymin=0.0859713636337,ymax=93.0542411085,ylabel={GPU footprint (GiB)},xtick={2,8,32,128,512},xticklabels={$2^{1}$,$2^{3}$,$2^{5}$,$2^{7}$,$2^{9}$},title={Memory},xticklabels=\empty]
\addplot+[sttex guide,dotted,forget plot] coordinates {(2,0.125) (4,0.25) (8,0.5) (16,1) (32,2) (64,4) (128,8) (256,16) (512,32) (1024,64)};
\addplot+[color=plotE69F00,mark=square*,mark size=1.6pt,line width=0.8pt,solid,forget plot] coordinates {(2,0.858703613281) (4,0.858703613281) (8,0.858703613281) (16,0.858703613281) (32,0.858703613281) (64,0.858703613281) (128,0.858703613281) (256,0.858703613281) (512,0.858703613281) (1024,0.858703613281)};
\addplot+[color=plot0072B2,mark=*,mark size=1.6pt,line width=0.8pt,solid,forget plot] coordinates {(2,1.07745361328)};
\nextgroupplot[xmin=1.37554181814,xmax=1488.86785774,ymin=0,ymax=69286.5260725,ylabel={Latency (ms)},xtick={2,8,32,128,512},xticklabels={$2^{1}$,$2^{3}$,$2^{5}$,$2^{7}$,$2^{9}$},ymode=normal,xlabel={$L$}]
\addplot+[sttex guide,dotted,forget plot] coordinates {(2,38248.485281) (4,39778.4246922) (8,41308.3641035) (16,42838.3035147) (32,44368.242926) (64,45898.1823372) (128,47428.1217484) (256,48958.0611597) (512,50488.0005709) (1024,52017.9399822)};
\addplot+[color=plotE69F00,mark=square*,mark size=1.6pt,line width=0.8pt,solid,forget plot] coordinates {(2,38248.485281) (4,39650.49217) (8,41062.4271105) (16,42469.8643335) (32,43903.812546) (64,45306.3296805) (128,46707.155949) (256,48086.3782525) (512,54843.940266) (1024,62987.750975)};
\addplot+[color=plot0072B2,mark=*,mark size=1.6pt,line width=0.8pt,solid,forget plot] coordinates {(2,3611.4899225)};
\nextgroupplot[xmin=1.37554181814,xmax=1488.86785774,ymin=0.0859713636337,ymax=93.0542411085,ylabel={GPU footprint (GiB)},xtick={2,8,32,128,512},xticklabels={$2^{1}$,$2^{3}$,$2^{5}$,$2^{7}$,$2^{9}$},xlabel={$L$}]
\addplot+[sttex guide,dotted,forget plot] coordinates {(2,0.125) (4,0.25) (8,0.5) (16,1) (32,2) (64,4) (128,8) (256,16) (512,32) (1024,64)};
\addplot+[color=plotE69F00,mark=square*,mark size=1.6pt,line width=0.8pt,solid,forget plot] coordinates {(2,0.889953613281) (4,0.889953613281) (8,0.889953613281) (16,0.889953613281) (32,0.889953613281) (64,0.889953613281) (128,0.889953613281) (256,0.889953613281) (512,0.889953613281) (1024,0.889953613281)};
\addplot+[color=plot0072B2,mark=*,mark size=1.6pt,line width=0.8pt,solid,forget plot] coordinates {(2,1.07745361328)};
\end{groupplot}
\node[rotate=90,font=\bfseries] at ([xshift=-2.4cm]xg c1r1.west) {$Q=1$};
\node[rotate=90,font=\bfseries] at ([xshift=-2.4cm]xg c1r2.west) {$Q=8$};
\end{tikzpicture}
\end{minipage}%
}
\caption{Delay-length scaling on RTX6000 at fixed $K=2^{20}$ and $D=16$ (paper profile). Rows: $Q=1$ and $Q=8$. Product latency uses a linear vertical axis and a base-two logarithmic delay axis. Memory includes setup. The ordinary RBF configurations at $L>2$ are excluded because they exceed the predefined computational or memory budgets.}
\label{fig:experiment2-length}
\xgemmIfLandscape
  \end{figure}
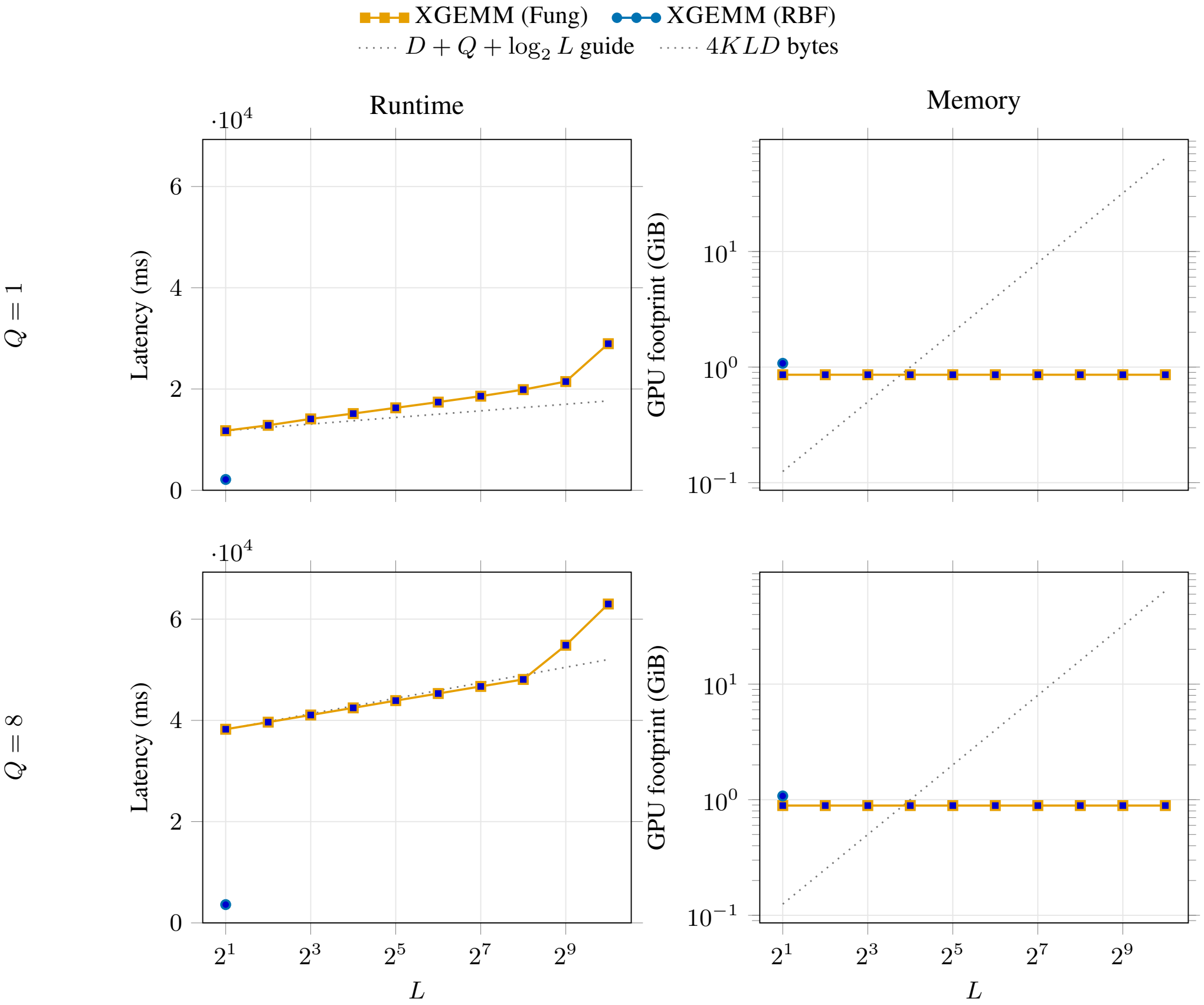
  \end{landscape}
  \xgemmRestoreColumns
\else
  \end{figure*}
\fi
\makeatother
\endgroup

\section{Conclusion}\label{sec:conclusion}

We have introduced \textsc{XGEMM}, a GPU-accelerated library for matrix-free exponential kernel products, together with a diagonal-streaming algorithm for time-delay kernels referred to as \emph{Fung's trick}.
Inspired by the IO-aware principles of \textsc{FlashAttention}, \textsc{XGEMM} combines tiled affinity evaluation, fused nonlinear transformations, and local reductions to eliminate quadratic intermediate storage without approximating the underlying kernel.
For symmetric kernels, a bidirectional reduction further reduces redundant arithmetic while preserving the symmetry of the computed off-diagonal kernel-tiles.

For time-delay embeddings, Fung's trick exploits the overlap between consecutive windows by expressing delayed linear affinities as filters along the diagonals of the original affinity matrix.
Analogous to the radix factorizations underlying fast Fourier transform algorithms \citep{heideman1985_gaussFFT}, the moving filter admits a multistage decomposition that allows intermediate results to be reused across computational tiles.
Although we have focused on radix-2 factorizations, the construction naturally generalizes to higher-radix and mixed-radix factorizations for compatible lag weights and window lengths.
The resulting algorithm reduces the arithmetic complexity of independently evaluated delayed affinities from $O(K^2LD)$ to $O((K^2+KL)(D+\log L))$, while retaining the matrix-free structure of \textsc{XGEMM}.

Our numerical experiments demonstrate the accuracy and scalability of these formulations, with diagonal streaming exhibiting approximately logarithmic runtime scaling in $L$ and a nearly constant memory footprint over the tested range.
Together, symmetry, diagonal reuse, and matrix-free evaluation facilitate large-scale nonlinear spectral analysis of high-dimensional and time-delay-embedded data \citep{candanedo2026_lisa}.

\appendix
\section{Matrix-Free Linear Singular-Spectrum Analysis}
\label{app:linearSSA}

In contrast to nonlinear kernel methods, linear Singular-Spectrum Analysis (SSA) admits a matrix-free factorization that avoids quadratic arithmetic and storage in the number of observations.
Let $\mathcal{R}^{(a)}\in\mathbb{R}^{K\times D}$ denote the lagged observation matrix with entries $\mathcal{R}^{(a)}_{Id}=R_{I+a,d}$.
The time-delay Gram matrix introduced in the main text can be expressed as
\begin{align*}
\tilde{\mathsf{G}}
&=\mathsf{G}\ast\mathcal{I}\\
&=\sum_{a=0}^{L-1}w_a
\mathcal{R}^{(a)}\mathcal{R}^{(a)\top}.
\end{align*}
By associativity, its action on $Q$ right-hand sides $V\in\mathbb{R}^{K\times Q}$ can be evaluated as
\begin{align}
\tilde{\mathsf{G}}V
&=\sum_{a=0}^{L-1}w_a
\mathcal{R}^{(a)}
\left(\mathcal{R}^{(a)\top}V\right).
\label{eq:ssa_matvec}
\end{align}
This formulation requires $O(KLDQ)$ arithmetic without explicitly constructing either the trajectory matrix or its Gram matrix.
Since the lagged observation matrices are slices of $\mathcal{R}$, processing one lag at a time requires only $O(ND+KQ+DQ)$ storage, excluding eigensolver workspace.

\paragraph{FFT acceleration.}
For uniform lag weights, the Hankel structure permits a further reduction in computational complexity through the convolution theorem.
Consider a single right-hand side $v\in\mathbb{R}^{K}$ and define the intermediate contractions
\begin{align*}
u_{ad}&=\sum_{J=1}^{K}R_{J+a,d}v_J,\\
y_I&=\frac{1}{L}\sum_{d=1}^{D}
\sum_{a=0}^{L-1}R_{I+a,d}u_{ad}.
\end{align*}
Both contractions are discrete cross-correlations and can therefore be evaluated using fast Fourier transforms.
The resulting matrix--vector product requires $O(DN\log N)$ arithmetic and $O(ND)$ storage.
Combined with iterative spectral decomposition, this provides a fast matrix-free formulation of SSA, consistent with the structured Hankel methods of \citet{korobeynikov2010_fastSSA}.

\paragraph{Relation to nonlinear kernel methods.}
The preceding factorization relies on the linearity of the delayed Gram operator.
For Gaussian delay kernels,
\begin{align*}
\tilde{\mathsf{K}}
&=\exp_{\odot}(-\beta\tilde{\mathcal{H}}),
\end{align*}
elementwise exponentiation generally destroys the low-rank factorization inherited from the trajectory matrix.
Consequently, the contractions in Eq.~\eqref{eq:ssa_matvec} cannot be directly transferred to finite-bandwidth Gaussian kernels.
Fung's trick instead exploits the diagonal-convolution structure of the underlying pairwise interactions prior to the nonlinear transformation.

\section*{Software and AI Assistance}

The numerical experiments use \textsc{NumPy} \citep{harris2020_numpy}, \textsc{JAX} \citep{bradbury2018_jax}, and \textsc{KeOps} \citep{charlier2021_keops}, with GPU kernels implemented using NVIDIA \textsc{CUDA} \cite{nickolls2008_cuda}.

OpenAI's \textsc{ChatGPT}, including GPT-6.2 \citep{openai2026_gpt62}, assisted with CUDA kernel development and optimization, software debugging, and manuscript preparation.
The author assumes full responsibility for the implementation, numerical results, and scientific conclusions.

\bibliographystyle{iclr}
\bibliography{references}

@article{jemwa2006_kernelSSA,
  author  = {Jemwa, Gorden T. and Aldrich, Chris},
  title   = {Classification of Process Dynamics with Monte Carlo Singular Spectrum Analysis},
  journal = {\href{https://www.sciencedirect.com/science/article/pii/S0098135405003108}{Comput. Chem. Eng.}},
  year    = {2006},
  volume  = {30},
  number  = {5},
  pages   = {816--831}
}

@article{bradbury2018_jax,
  author = {James Bradbury and Roy Frostig and Peter Hawkins and Matthew James Johnson and Yash Katariya and Chris Leary and Dougal Maclaurin and George Necula and Adam Paszke and Jake Vander{P}las and Skye Wanderman-{M}ilne and Qiao Zhang},
  title = {{JAX}: composable transformations of {P}ython+{N}um{P}y programs},
  journal = {\href{https://github.com/jax-ml/jax}{GitHub:jax}},
  year = {2018},
}

@article{nickolls2008_cuda,
  author  = {Nickolls, John and Buck, Ian and Garland, Michael and Skadron, Kevin},
  title   = {Scalable Parallel Programming with {CUDA}},
  journal = {\href{https://dl.acm.org/doi/10.1145/1365490.1365500}{ACM Queue}},
  year    = {2008},
  volume  = {6},
  number  = {2},
  pages   = {40--53}
}

@article{harris2020_numpy,
  author  = {Harris, Charles R. and Millman, K. Jarrod and van der Walt, St{\'e}fan J. and Gommers, Ralf and Virtanen, Pauli and Cournapeau, David and Wieser, Eric and Taylor, Julian and Berg, Sebastian and Smith, Nathaniel J. and Kern, Robert and Picus, Matti and Hoyer, Stephan and van Kerkwijk, Marten H. and Brett, Matthew and Haldane, Allan and del R{\'i}o, Jaime Fern{\'a}ndez and Wiebe, Mark and Peterson, Pearu and G{\'e}rard-Marchant, Pierre and Sheppard, Kevin and Reddy, Tyler and Weckesser, Warren and Abbasi, Hameer and Gohlke, Christoph and Oliphant, Travis E.},
  title   = {Array Programming with {NumPy}},
  journal = {\href{https://www.nature.com/articles/s41586-020-2649-2}{Nature}},
  year    = {2020},
  volume  = {585},
  number  = {7825},
  pages   = {357--362}
}

@inproceedings{feydy2020_symbolicMatrices,
  author    = {Feydy, Jean and Glaun{\`e}s, Joan Alexis and Charlier, Benjamin and Bronstein, Michael M.},
  title     = {Fast Geometric Learning with Symbolic Matrices},
  booktitle = {\href{https://papers.neurips.cc/paper/2020/hash/a6292668b36ef412fa3c4102d1311a62-Abstract.html}{NeurIPS}},
  year      = {2020},
  volume    = {33},
  pages     = {14448--14462}
}

@article{aristoff2024_featurizingKoopman,
  author  = {Aristoff, David and Copperman, Jeremy and Mankovich, Nathan and Davies, Alexander},
  title   = {Featurizing {Koopman} Mode Decomposition for Robust Forecasting},
  journal = {\href{https://pubs.aip.org/aip/jcp/article/161/6/064103/3307447/Featurizing-Koopman-mode-decomposition-for-robust}{J. Chem. Phys.}},
  year    = {2024},
  volume  = {161},
  number  = {6},
  pages   = {064103}
}

@techreport{openai2026_gpt62,
    author      = {{OpenAI}},
    title       = {{GPT-6.2 in ChatGPT System Card}},
    institution = {OpenAI},
    year        = {2026},
    month       = nov,
    url         = {https://deploymentsafety.openai.com/gpt-6-2-chatgpt/gpt-6-2-chatgpt.pdf}
}

@article{candanedo2026_attentionGeometry,
  author  = {Candanedo, Julio},
  title   = {Attention Geometry},
  journal = {\href{https://arxiv.org/abs/2604.09560}{arXiv:2604.09560}},
  year    = {2026}
}

@article{charlier2021_keops,
  author  = {Charlier, Benjamin and Feydy, Jean and Glaun{\`e}s, Joan Alexis and Collin, Fran{\c{c}}ois-David and Durif, Ghislain},
  title   = {Kernel Operations on the GPU, with Autodiff, without Memory Overflows},
  journal = {\href{https://jmlr.org/papers/v22/20-275.html}{JMLR}},
  year    = {2021},
  volume  = {22},
  number  = {74},
  pages   = {1--6},
  note    = {\href{https://arxiv.org/abs/2004.11127}{arXiv:2004.11127}}
}

@inproceedings{dao2022flashattention,
  author    = {Dao, Tri and Fu, Daniel Y. and Ermon, Stefano and Rudra, Atri and R{\'e}, Christopher},
  title     = {{FlashAttention}: Fast and Memory-Efficient Exact Attention with {IO}-Awareness},
  booktitle = {\href{https://proceedings.neurips.cc/paper/2022/hash/67d57c32e20fd0a7a302cb81d36e40d5-Abstract.html}{NeurIPS}},
  year      = {2022},
  volume    = {35},
  pages     = {16344--16359}
}

@article{fung2016_timingUncertainty,
  author  = {Fung, R. and Hanna, A. M. and Vendrell, O. and Ramakrishna, S. and Seideman, T. and Santra, R. and Ourmazd, A.},
  title   = {Dynamics from noisy data with extreme timing uncertainty},
  journal = {\href{https://doi.org/10.1038/nature17627}{Nature}},
  year    = {2016},
  volume  = {532},
  number  = {7600},
  pages   = {471--475}
}

@article{giannakis2012_nlsa,
  author  = {Giannakis, Dimitrios and Majda, Andrew J.},
  title   = {Nonlinear Laplacian spectral analysis for time series with intermittency and low-frequency variability},
  journal = {\href{https://doi.org/10.1073/pnas.1118984109}{PNAS}},
  year    = {2012},
  volume  = {109},
  number  = {7},
  pages   = {2222--2227}
}

@inproceedings{takens1981_delayEmbedding,
  author    = {Takens, Floris},
  title     = {Detecting strange attractors in turbulence},
  booktitle = {\href{https://doi.org/10.1007/BFb0091924}{Dynamical Systems and Turbulence, Warwick 1980}},
  year      = {1981},
  series    = {Lecture Notes in Mathematics},
  volume    = {898},
  pages     = {366--381}
}

@book{strogatz2015_nonlinearDynamicsChaos,
  author    = {Strogatz, Steven H.},
  title     = {\href{https://www.routledge.com/Nonlinear-Dynamics-and-Chaos-With-Applications-to-Physics-Biology-Chemistry-and-Engineering/Strogatz/p/book/9780813349107}{Nonlinear Dynamics and Chaos: With Applications to Physics, Biology, Chemistry, and Engineering}},
  publisher = {Westview Press},
  year      = {2015},
  edition   = {2}
}

@article{Efimov1983,
  title={About possibility of forecasting of cyclic variability for mammal abundance},
  author={Efimov, V. M. and  Galaktionov, Yu. K.},
  year={1983},
  journal={Zhurnal Obshchei Biologii}
}

@article{heideman1985_gaussFFT,
  author  = {Heideman, Michael T. and Johnson, Don H. and Burrus, C. Sidney},
  title   = {Gauss and the History of the Fast Fourier Transform},
  journal = {\href{https://link.springer.com/article/10.1007/BF00348431}{Arch. Hist. Exact Sci.}},
  year    = {1985},
  volume  = {34},
  number  = {3},
  pages   = {265--277}
}

@book{Golyandina2001,
  title={Analysis of Time Series Structure: SSA and Related Techniques},
  author={Golyandina, Nina and Nekrutkin, Vladimir and Zhigljavsky, Anatoly A.},
  year={2001},
  publisher={\href{https://www.taylorfrancis.com/books/mono/10.1201/9780367801687/analysis-time-series-structure-vladimir-nekrutkin-nina-golyandina-anatoly-zhigljavsky}{Chapman and Hall/CRC}}
}

@article{BroomheadKing1986,
  title={Extracting qualitative dynamics from experimental data},
  author={Broomhead, D.S. and King, G.P.},
  year={1986},
  journal={\href{https://www.sciencedirect.com/science/article/abs/pii/016727898690031X}{Physica D: Nonlinear Phenomena}},
  volume  = {20},
  number  = {2--3},
  pages   = {217--236},
  doi     = {10.1016/0167-2789(86)90031-X},
}

@article{candanedo2026_lisa,
  author  = {Candanedo, Julio},
  title   = {{LISA}: Laplacian In-context Spectral Analysis},
  journal = {\href{https://arxiv.org/abs/2602.04906}{arXiv:2602.04906}},
  year    = {2026}
}

@article{korobeynikov2010_fastSSA,
  author  = {Korobeynikov, Anton},
  title   = {Computation- and Space-Efficient Implementation of {SSA}},
  journal = {\href{https://doi.org/10.4310/SII.2010.v3.n3.a9}{Stat. Interface}},
  year    = {2010},
  volume  = {3},
  number  = {3},
  pages   = {357--368},
  note    = {\href{https://arxiv.org/abs/0911.4498}{arXiv:0911.4498}}
}

\end{document}